\documentclass[aps,notitlepage,superscriptaddress,longbibliography,10pt,nofootinbib,prx,floatfix]{revtex4-2} 
\usepackage[utf8]{inputenc}
\usepackage{graphicx}
\usepackage{hyperref}
\usepackage[dvipsnames]{xcolor}

\usepackage{amsmath,amsthm,amssymb,mathtools,bm}
\usepackage{float} 
\usepackage{multirow}
\usepackage{braket}
\usepackage{bbm,bm}
\usepackage{microtype}
\usepackage{hyperref}

\newcommand{\E}{\mathbb{E}}
\newcommand{\Cov}{\operatorname{Cov}}

\newcommand{\Order}{\mathcal{O}}

\begin{document}
\title{Inference of Dominance effects from Evolving Diploid Populations}

\author{Hong-Li Zeng}
\email{hlzeng@njupt.edu.cn}
\affiliation{School of Science, Nanjing University of Posts and Telecommunications, \\ National Laboratory of Solid State Microstructures, Nanjing University, Nanjing 210093, CHINA; \\ Key Laboratory of Radio and Micro-Nano Electronics of Jiangsu Province, Nanjing, 210023, CHINA}

\author{Erik Aurell}  
\email{eaurell@kth.se}
\affiliation{
Department of Computational Science and Technology,\\
KTH Royal Institute of Technology,
AlbaNova University Center, SE-106 91 Stockholm, SWEDEN\\} 
\date{\today}

\begin{abstract}
Inferring multilocus fitness landscapes in diploid populations requires disentangling additive, dominance, and epistatic effects, yet 
many approaches in current use are
commonly formulated in terms of gametic associations. Here we develop a diploid quasi-linkage equilibrium (QLE) framework incorporating additive effects, dominance, pairwise epistasis, recombination, and symmetric mutation. Using an Ising representation of the gamete pool, we reconstruct pairwise epistatic coefficients from stationary and time-dependent gametic couplings. After correcting for the inferred epistatic background, we separate additive and dominance effects through the frequency dependence of the single-locus dynamics.
We validate the framework using diploid Wright-Fisher simulations with fully connected Gaussian epistasis and examine reconstruction accuracy across different population sizes, observation times, epistatic strengths, recombination probabilities, and mutation rates. The results demonstrate that epistatic correction substantially improves 
of dominance, while strong epistasis combined with weak recombination increases 
reconstruction errors. Our findings establish a framework for jointly inferring additive, dominance, and epistatic fitness effects from time-resolved genetic data in diploid populations.

\end{abstract}
\maketitle
The fundamental property of life is evolution~\cite{Dobzhansky1964}. The concept works from the smallest scale of single nucleotide changes that perhaps modify the properties of a single enzyme, to the emergence of new biological functions and  organs, and over time species and ecosystems. Over moderate time scales evolution mainly changes the distribution of individuals in a population over a fixed, albeit enormously large, set of genotypes, by mutations, selection, recombination, and other evolutionary forces such as genetic drift (finite-$N$ effects), and migration. Of these, fitness 
is the propensity of an individual to generate offspring in a given environment~\cite{Maynard-Smith1989}; as a function of genotype it can be conceptualized as a fitness landscape~\cite{Wright1932,Waddington1942,Huang2012,deVisser2014}.

Inferring the fitness landscape from the genetic composition of an evolving population is a fundamental problem in population genetics, which has become
feasible from large sets of viral genomes collected during the COVID19 pandemic~\cite{Rodriguez-Rivas2022,Donker2024,Zeng2025BioPys}.
Analogous tasks have also recently been performed from large sets of ancient human DNA~\cite{Mathieson2015,Irving-Pease2024,Akbari2026}.
In diploid organisms, the fitness effects of alleles depend not only on their individual contributions from single loci, but also on interactions 
between loci (epistasis) and on the variants at two sister chromosomes at the same locus (dominance) ~\cite{BartonTurelli1991,KirkpatrickJohnsonBarton2002,DiLohmueller2024,LiBank2024}. These two non-additive contributions modify evolutionary trajectories, and complicate the interpretation of allele-frequency changes. In particular, selection at one locus typically depends on both its heterozygous state and the genetic background at other loci. Recovering the distinct contributions of epistasis and dominance from population-level genetic data is therefore an important inverse problem~\cite{Manrubia2021,Srivastava2026}.

The increasing availability of temporally sampled genetic data offers direct insights into evolutionary dynamics and has motivated extensive recent method development.
For single-locus evolutionary model for each candidate locus, spectral methods have been developed to infer general diploid selection from allele-frequency time series~\cite{SteinrueckenBhaskarSong2014}, while Bayesian approaches provide complementary strategies for inferring selection from temporal genetic data~\cite{SchraiberEvansSlatkin2016}. More recent studies have further advanced the inference of general diploid selection~\cite{FineSteinruecken2025,ChengSteinruecken2025}. These methods have demonstrated that heterozygote fitness effects can be inferred from temporal observations. 
However, in a multilocus population, the trajectory of a focal allele also reflects selection acting at other loci through genetic associations, making it difficult to attribute the observed change uniquely to its additive and dominance effects.
Marginal path likelihood (MPL) uses the covariance structure of evolutionary trajectories to infer selection in linked populations~\cite{Sohail2021}. Extensions of this approach allow pairwise epistatic interactions to be reconstructed jointly with single-locus selection coefficients~\cite{Sohail2022}, while subsequent covariance-factorization methods have improved the computational scalability of epistasis inference~\cite{ShimagakiBarton2025}. These results establish the importance of separating direct fitness interactions from associations generated by shared evolutionary histories. By themselves they however do not provide the diploid decomposition of a multilocus fitness landscape into additive, epistatic and dominance contributions as we will consider here.

Quasi-linkage equilibrium (QLE)
is a theory of the evolution of a distribution over 
genotypes which applies when recombination dissipates linkage disequilibrium sufficiently rapidly relative to its generation by selection~\cite{Kimura1965,NeherShraiman2011}. In this regime, the stationary gametic distribution is approximated by an Ising-like model with single-locus fields and weak pairwise couplings. 
This precise mathematical structure, formally identical to equilibrium thermodynamics of an associated classical spin system,
can be related to epistatic fitness interactions, forming the basis of QLE inference methods
where advances in inverse-Ising and inverse-Potts techniques 
~\cite{Nguyen2017,cocco2018inverse}
are leveraged to retrieve model parameters from sample data
~\cite{DichioZengAurell2023}.
The dynamics in a QLE phase, both fluctuations and relaxation to equilibrium, is similar to non-equilibrium thermodynamics, though also embodying specific mechanisms and dependencies, and has also been used for inference~\cite{Zeng2022,DichioZengAurell2023}
In general, inference accuracy (by any method) depends on the competition between selection, recombination, and stochastic fluctuations, as illustrated most recently by comparisons of QLE- and trajectory-based approaches across evolutionary regimes~\cite{Zeng2026,ShimagakiBarton2026}. For diploid populations, however, the QLE phase has not been discussed in equal detail and
dominance poses a distinct inference problem: it acts between the two homologous copies of a locus and is not itself a pairwise coupling between different loci in a gametic haplotype.

Here we develop a QLE-based framework for reconstructing a diploid fitness landscape containing additive effects $a_i$, dominance effects $d_i$, and pairwise additive-by-additive epistasis $f_{ij}$. 
This extends our earlier introduction of QLE-based inference in stationary state in haploid populations~\cite{ZengAurell2020}, the generalization of this
to higher mutation rates~\cite{Mauri2020} and to
to non-stationary states~\cite{Zeng2022} and to include migration between sub-populations~\cite{huang2026fitnessinferencepresencemigrations}.
As in previous contributions, 
we combine information from gametic correlations with that from time-resolved allele-frequency dynamics. 
In contrast to previous contributions we here separate the genomes of gametes assumed to be in QLE from the genomes of somatic cells, which determine fitness. We take fitness to be comprised of additive fitness, epistatic fitness, which we take to be pairwise, and dominance.
We first infer epistatic coefficients from gametic pairwise couplings using stationary and time-dependent QLE relations, accounting for recombination and symmetric mutation. The resulting epistatic estimates are then used to correct the effective selective field in the single-locus dynamics. To leading order, the corrected field takes the form $a_i-d_i\chi_i$, where $\chi_i$ is the mean gametic allele state. Thus, its intercept and frequency dependence provide separate estimates of additive and dominance effects. This strategy thus exploits a dynamical signature of dominance rather than attempting to read dominance directly from the gametic coupling matrix.

We test the framework in diploid Wright--Fisher simulations with fully connected pairwise epistasis. The numerical results demonstrate a frequency-dependent signature of dominance and an improvement obtained by correcting for the inferred epistatic background. We determine the dependence of reconstruction accuracy on population size, observation time, epistatic strength, recombination rate, and mutation rate. The analytical constructions together with the numerical tests identify the information and evolutionary regimes required for reliable inference of dominance in evolving diploid multilocus populations.

\section{Diploid quasi-linkage equilibrium}
\subsection{Model and diploid fitness landscape.} 
\label{sec:model_and_fitness}
The setting of our study is a randomly mating diploid Wright-Fisher population with $L$ biallelic loci. A gametic haplotype is represented by a binary  spin vector $\bm{s}=(s_1,\ldots,s_L),~s_i\in\{-1,+1\},$ and  its distribution in the gamete pool at generation $t$ is denoted by $P_t(\bm{s})$. We associate $s_i=-1$ and $s_i=+1$ with alleles $a$ 
(mutant or alternate allele) and 
$A$ (wildtype or reference allele), respectively.

A diploid individual is formed by two gametic haplotypes, denoted by $\bm{x}$ and $\bm{y}$, each taking values in the same state space as $\bm{s}$. Under random mating, $\bm{x}$ and $\bm{y}$ are independent draws from the gamete pool, so that the pre-selection diploid distribution factorizes as 
$$P_t(\bm{x},\bm{y})
= P_t(\bm{x})P_t(\bm{y}).$$
For each locus $i$,  the additive genotype variable and the heterozygosity indicator are defined as
\begin{equation}
\label{eq:diploid_variables}
A_i = \frac{x_i+y_i}{2} \in\{-1,0,+1\}, ~~
D_i = \frac{1-x_i y_i}{2} \in\{0,1\}.
\end{equation}
The three possible diploid genotypes of classical Mendelian genetics are thus represented as
$$
\begin{array}{c|cc}
\text{Genotype} & A_i & D_i\\
\hline
aa & -1 & 0\\
Aa & 0 & 1\\
AA & +1 & 0
\end{array}
$$
in which $A_i$ quantifies the signed allelic dosage, and $D_i$ heterozygosity.

Following standard multilocus representations of diploid fitness in which genotypic effects are decomposed into additive, dominance, and epistatic contributions \cite{BartonTurelli1991,NeherShraiman2011}, we parameterize the diploid Malthusian fitness as
\begin{equation}
F(\bm{x},\bm{y})
= F_0 + \sum_i a_i A_i
+ \sum_i d_i D_i
+ \sum_{i<j} f_{ij} A_i A_j,
\label{eq:diploid_fitness}
\end{equation}
with $a_i$ and $d_i$ denote the additive and dominance contributions at locus $i$, respectively. $f_{ij}$ represents the pairwise additive-by-additive epistatic interaction between loci $i$ and $j$. Higher-order epistatic interactions are neglected.

Compared to a more realistic picture of fitness in sexual organisms, the model considered here tacitly incorporates several important idealizations.
First and foremost, we assume random mating, meaning that the probability of two gametes to form a new diploid individual does not depend on the genotypes of the gametes, or, hence, of their parent diploid organisms. 
The important mechanisms of sexual selection~\cite{Darwin1871} and mate choice~\cite{Bateson1983} (non-random mating) are hence not taken into account.

Contrary to what we assume here, the fitness effect of a genetic variant also does not need to be the same when instantiated in a female or in a male. This pertains especially to variants on the sex chromosomes ($X$ and $Y$ in mammals) which a female and male carry in different combinations (respectively $XX$ and $XY$).  
On a related note, our formalism does not distinguish $Aa$ and $aA$, but in mammals one of these alleles has been inherited from the mother and one from the father, and about 1\% of human genes show 
maternal or paternal imprinting~\cite{Tucci2019}. Hence, the contributions of $Aa$ and $aA$ are not, in fact, always the same. 
Finally, some genetic information is encoded in mitochondria and some on the main part of the male sex chromosome $Y$ both of which are inherited asexually, as haplotypes. A fully realistic model of \textit{e.g.} human fitness would hence have to be hybrid haploid-diploid model.

\subsection{Gamete-pool QLE representation.}
With the above provisos, to describe the evolving population, we consider the  gamete-pool distribution $P_t(\bm{s})$. In the QLE regime, where linkage disequilibrium remains weak, this distribution can be represented to pairwise order by an Ising-like exponential family~\cite{kimura1965attainment, NeherShraiman2011},   
\begin{equation}
P_t(\bm{s})
= \frac{1}{Z_t}
\exp\left[\sum_i h_i(t)s_i
+ \sum_{i<j}J_{ij}(t)s_i s_j \right],
\label{eq:qle_distribution}
\end{equation}
where $h_i$ and $J_{ij}$ are effective statistical fields and pairwise couplings, respectively. 
In earlier work~\cite{DichioZengAurell2023} we have taken \eqref{eq:qle_distribution} to be one defining characteristics of a QLE state, the other being the factorization of 2-genome distributions, analogous to the  \textit{Sto{\ss}zahlansatz}.
Importantly, the parameters $h_i$ and $J_{ij}$ 
characterize the population distribution and should not be confused with the underlying fitness parameters. 

The corresponding single-locus means, connected pairwise correlations, and single-locus variances are 
\begin{equation}
\begin{aligned}
\chi_i(t)&=\langle s_i\rangle_t,\\
C_{ij}(t)&= \langle s_i s_j\rangle_t
- \chi_i(t)\chi_j(t),\\
v_i(t)&=1-\chi_i^2(t).
\label{eq:QLE_moments}
\end{aligned}
\end{equation}
To leading order in the weak-coupling expansion,
\begin{equation}
C_{ij} = v_i v_j J_{ij} + \Order(J^2),
\label{eq:weak_coupling_relation}
\end{equation}
Thus, in the context of the exponential probability distribution in \eqref{eq:qle_distribution},
the $J_{ij}$ measure
the direct statistical coupling between loci while $C_{ij}$ is the corresponding observable gametic correlation. Indirect contributions mediated through other loci enter only at higher order.

\subsection{Evolutionary operators and QLE regime}
\label{sec:evolutionary-operators-QLE-regime}
\paragraph{Diploid selection.} The gamete-pool distribution evolves through diploid selection, meiosis and recombination, and mutation. Under weak selection, the change of an observable $X$ induced by fitness weighting can be expanded as
\begin{equation}
\frac{\langle X e^F\rangle}
{\langle e^F\rangle}
= \langle X\rangle
+ \Cov(X,F) + \Order(F^2).
\label{eq:weak_selection}
\end{equation}
Selection therefore changes the gametic moments through their covariance with the diploid fitness function. 
Under random mating, a diploid individual carrying gametes $\bm{x}$ and $\bm{y}$  occurs with probability $P_t(\bm{x})P_t(\bm{y})$. Selection reweights this distribution according to the diploid Malthusian fitness in Eq.~\ref{eq:diploid_fitness},
\begin{equation}
P_t^{S}(\bm{x},\bm{y})
=
\frac{
P_t(\bm{x})P_t(\bm{y})
e^{F(\bm{x},\bm{y})}
}{
\overline W_t
},
\label{eq:selected_diploid}
\end{equation}
where $\overline W_t$ is the mean reproductive fitness. Because $F(\bm{x},\bm{y})$ contains additive, dominance, and pairwise epistatic terms, selection generates both within-gamete and cross-gamete statistical associations. The explicit $2L$-spin form of the selected diploid distribution is given in Appendix~\ref{app:diploid_selection}.

\paragraph{Meiosis and recombination.}
Meiosis is the type of cell division whereby diploid germline cells yield haploid gametes. Recombination is the general process by which two parents mix their genomic material to produce an offspring by one or another form of sex. In mammals recombination happens in the germline before meiosis, wherein the two chromosomes in an autosomal chromosome pair inherited respectively from the grandmother and the grandfather are mixed (cross-over process), and only one of them is then passed on to the gamete. 
In a female also the two $X$ chromosomes recombine,
while in a male a small part of the $Y$
chromosome (the \textit{Pseudoautosomal Regions} (PARs)~\cite{Graves1998})
recombines with the male's $X$ chromosome, while the rest 
of $Y$ is
(except for mutations)
inherited unchanged from father to son.
The number of crossovers in the production
of gametes in a human female and male (oogenesis and spermatogenesis) has been reported to be respectively about $70$ and $40$~\cite{Gruhn2013}; both processes are of continued medical interest~\cite{Carioscia2026}.

Meiosis and recombination act differently on single-locus and pairwise statistics. For a diploid individual carrying gametes $\bm{x}$ and $\bm{y}$, the expected allelic state of an offspring gamete at locus $i$ is
\begin{equation}
\E[z_i\mid\bm{x},\bm{y}]
= \frac{x_i+y_i}{2}
= A_i,
\label{eq:single_locus_transmission}
\end{equation}
hence recombination does not directly alter single-locus allele frequencies.  
On the other hand, for two loci $i,j$ separated by recombination fraction $r_{ij}$, 
\begin{equation}
\E[z_i z_j\mid\bm{x},\bm{y}]
= \frac{1-r_{ij}}{2}(x_i x_j+y_i y_j)
+ \frac{r_{ij}}{2}(x_i y_j+y_i x_j).
\label{eq:recombination_pair}
\end{equation}
showing that recombination relaxes pairwise gametic associations.

\paragraph{Symmetric mutation.}
In a further idealization we assume that
mutations act independently and symmetrically at each 
locus, and we only consider single-nucleotide changes, not insertions nor deletions.
For a pre-mutation gamete $\bm z$ and a post-mutation gamete $\bm u$ \textit{therefore}
\begin{equation}
M(\bm u\mid\bm z)
= \prod_i \left[ (1-\mu_i)\delta_{u_i,z_i}
+\mu_i\delta_{u_i,-z_i}\right].
\label{eq:mutation_kernel}
\end{equation}
The resulting attenuation of the single-locus means and pairwise gametic correlations is derived in Appendix~\ref{app:mutation}.

\paragraph{QLE regime.} The standard QLE approximation applies when recombination relaxes gametic associations more faster than selection changes allele frequencies. Generally the relative locus pairs meet,
\begin{equation}
r_{ij} \gg |a_i|,\;|d_i|,\;|f_{ij}|,
\qquad
N r_{ij}\gg 1,
\end{equation}
The above conditions ensure weak linkage disequilibrium by requiring recombination to dominate both selection-induced associations and finite-population fluctuations.
A QLE state also exists for mutation rates as large or larger than recombination rates~\cite{Mauri2020,DichioZengAurell2023}, but with other relations to underlying evolutionary parameters that have to be established by other methods than straightforward perturbation theory.
Though these more involved formulae are more realistic for \textit{e.g.} human where the number of mutations per generation has been reported to be around $60$
~\cite{Kong2012}
they will for simplicity not be considered here.

\section{Inference of the diploid fitness landscapes}
\label{sec:Inference_diploid_fitness}
\subsection{Reconstruction of gametic couplings}
\label{sec:nMF_Jij}
The inverse procedure starts from the reconstruction of the statistical couplings $J_{ij}$ in  the gamete-pool distribution of Eq.~\eqref{eq:qle_distribution}. With sampled gametes at a given generation, the empirical single-locus means $\hat\chi_i$ and connected covariance matrix $\hat C_{ij}$ were estimated analogous to Eq.~\eqref{eq:QLE_moments}, replacing ensemble averages $\langle \cdot \rangle_t$ with sample averages. Within the naive mean-field (nMF) approximation to the inverse Ising problem, the direct pairwise couplings are then estimated as
\begin{equation}
\hat J_{ij}
= - \left( \hat{\mathbf C}^{-1} \right)_{ij}, \qquad i\neq j,
\label{eq:nmf_coupling}
\end{equation}
with $\hat J_{ii}=0$.
The reconstructed $\hat{J}_{ij}$ was used to infer the epistatic fitness coefficients $f_{ij}$.

We note that \eqref{eq:nmf_coupling} is only the simplest inverse Ising formula, of which other notable ones include pseudo-likelihood methods and Bethe approximation-based methods. For a comprehensive review see \cite{Nguyen2017}, for later development see \textit{e.g.} \cite{Lokhov2018}. As we here focus on the weak interaction regime these more involved inference formulas will not be used here.

\subsection{Inference of pairwise epistatic effects}
\label{sec:epistasis_inference}

With the reconstructed gametic couplings $J_{ij}$, pairwise epistatic effects can be inferred from their QLE dynamics. To leading order in weak selection and weak linkage disequilibrium,
\begin{equation}
J_{ij}(t+1)
= m\left[(1-r_{ij})J_{ij}(t)
+\frac{f_{ij}}{4}\right],
\,
m\equiv (1-2\mu)^2 
\label{eq:Jij_one_step}
\end{equation}
where $r_{ij}$ is the recombination fraction between loci $i$ and $j$, and $m$ describes the attenuation of pairwise gametic correlations by mutation. The first term represents the relaxation of existing gametic associations, whereas the second term represents their generation by epistatic selection. A derivation of Eq.~\eqref{eq:Jij_one_step} from the selection, recombination, and mutation operators is \textbf{included} in Appendix~\ref{app:Jij_dynamics}.

In a stationary state, where
$J_{ij}(t+1)=J_{ij}(t)$, Eq.~\eqref{eq:Jij_one_step} yields the estimator
\begin{equation}
\hat f_{ij}^{\rm stat}
= 4\hat J_{ij}
\left[ \frac{1}{(1-2\mu)^2}-(1-r_{ij})
\right].
\label{eq:fij_stationary_estimator}
\end{equation}
with $\hat{J}_{ij}$ reconstructed from Eq.~\eqref{eq:nmf_coupling}.  
For weak mutation, $\frac{1}{(1-2\mu)^2} \simeq 1+4\mu$, Eq.~\eqref{eq:fij_stationary_estimator} reduces to 
\begin{equation}
\hat f_{ij}^{\rm stat}
\simeq
4(r_{ij}+4\mu)\hat J_{ij}
\label{eq:fij_stationary_weakmu}
\end{equation}
which for $\mu=0$ is the original QLE relation found in \cite{Kimura1965}, extended in \cite{NeherShraiman2011}, and first tested as an inference formula in~\cite{ZengAurell2020}.

Time-resolved data additionally allow for transient QLE dynamics to be exploited in fitness inference. Defining $q_{ij}\equiv m(1-r_{ij})$, iteration of Eq.~\eqref{eq:Jij_one_step} over $\Delta$ generations gives a dynamic estimator
\begin{equation}
\hat f_{ij}^{\rm dyn}
= \frac{4(1-q_{ij})}
{m(1-q_{ij}^{\Delta})}
\left[ \hat J_{ij}(t+\Delta)
- q_{ij}^{\Delta}\hat J_{ij}(t)
\right].
\label{eq:fij_dynamic_estimator}
\end{equation}
The two estimators 
\eqref{eq:fij_stationary_estimator}
and \eqref{eq:fij_dynamic_estimator}
exploit different information from the same QLE dynamics. The stationary estimator uses the quasi-stationary balance between the generation and relaxation of gametic associations, whereas the dynamic estimator additionally retains information contained in their temporal evolution. 
The dynamic generator is generally more accurate, but as it relies on more information, \textit{e.g.} observation time-stamps, it may be more demanding to use on real data. 

In the limit of weak mutation and recombination, assuming that the gametic couplings vary slowly between successive generations, the discrete recursion in Eq.~(13) can be approximated by a continuous-time equation. Expanding $(1-2\mu)^2\simeq 1-4\mu$ and identifying $J_{ij}(t+1)-J_{ij}(t)$ with $dJ_{ij}/dt$ to leading order, we obtain
$$ \frac{dJ_{ij}}{dt}
\simeq \frac{f_{ij}}{4}-(r_{ij}+4\mu)J_{ij}. $$
This yields a continuous-time estimator for pairwise epistasis,
$$ \hat f_{ij}^{\mathrm{cont}}(t)
\simeq 4\left[
\frac{d\hat J_{ij}(t)}{dt}
+(r_{ij}+4\mu)\hat J_{ij}(t)
\right]. $$
The stationary solution in Eq.~\eqref{eq:fij_stationary_weakmu} is then recovered by setting $dJ_{ij}/dt=0$.

Since the stationary and dynamic estimators yield closely consistent inference, we report the stationary-weighted estimates of the numerical analysis in Sec.~\ref{sec:numerical-validation}.

\subsection{Inference of additive and dominance effects}
\label{sec:additive_dominance_inference}
With the reconstructed pairwise epistatic effect in Sec.~\ref{sec:epistasis_inference}, the additive and dominance coefficients are inferred from the weak-effect continuous-time limit $\chi_i(t+1)- \chi_i(t)\simeq\dot{\chi}_i$.
To the leading order, the single-locus mean 
allele frequencies obey 
\begin{equation}
\dot{\chi}_i
=
\frac{1-\chi_i^2}{2}
\left[
a_i-d_i\chi_i
+\sum_{j\neq i}f_{ij}\chi_j
\right]
-2\mu_i\chi_i
+O(\epsilon C,\epsilon^2),
\label{eq:single_locus_dynamics}
\end{equation}
as derived in Appendix~\ref{app:single_locus_dynamics}. 

By rearranging Eq.~\eqref{eq:single_locus_dynamics}, 
we define a mutation-adjusted normalized allele frequency change rate 
$$ B_i(t) \equiv
\frac{2[\dot{\chi}_i(t)+2\mu_i\chi_i(t)] }{1-\chi_i^2(t)}
$$
The epistatic contribution
in \eqref{eq:single_locus_dynamics}
can be substituted for the values
inferred in Sec.~\ref{sec:epistasis_inference} using either the the stationary or the dynamic estimator, $\alpha\in\{\mathrm{stat},\mathrm{dyn}\}$.
Hence we have
\begin{equation}
Y_i^{(\alpha)}(t)
\equiv
B_i(t)
-
\sum_{j\neq i}
\hat f_{ij}^{(\alpha)}\chi_j(t)
\simeq
a_i-d_i\chi_i(t).
\label{eq:ad_regression}
\end{equation}
and $a_i$ and $d_i$ are obtained from a linear regression of $Y_i^{(\alpha)}$ against $\chi_i$.
For sampled states indexed by $k$, let
$x_k=\chi_i(t_k)$ and $y_k=Y_i^{(\alpha)}(t_k)$, with regression weights $w_k$. Defining the weighted means
\begin{equation}
\label{eq:weighte_means}
\bar x_w=\frac{\sum_k w_k x_k}{\sum_k w_k},
\qquad
\bar y_w=\frac{\sum_k w_k y_k}{\sum_k w_k},
\end{equation}
the additive and dominance coefficients are estimated as
\begin{equation}
\begin{aligned}
\hat d_i^{(\alpha)}
&= - \frac{\sum_k w_k(x_k-\bar x_w)(y_k-\bar y_w)}{
\sum_k w_k(x_k-\bar x_w)^2},\\
\hat a_i^{(\alpha)}
&= \bar y_w+\hat d_i^{(\alpha)}\bar x_w .
\end{aligned}
\label{eq:ad_estimators}
\end{equation}
The state-dependent regression weights used in the numerical implementation are specified in Sec.~\ref{sec:numerical_details}.
If $\chi_i$ does not change during a simulation, or is constant in time in data from observations, dominance effects cannot be separated from additive fitness
using \eqref{eq:ad_estimators}, which can be seen as a special case of 
a general limitation on dominance inference~\cite{Barton-personal-communication}.

\section{Numerical simulation setup}
\label{sec:numerical_methods}
The analytical results were tested using controlled diploid Wright-Fisher simulations that followed the 
postulated
life cycle of random mating, diploid selection, meiosis and recombination, and mutation. 
Executed in series one after another these
processes define a one-generation update of the gamete-pool distribution detailed in Appendix~\ref{app:one-recursion}. 
We first validated the above individual effects  in simplified settings, and then combined all components in a fully connected multilocus fitness landscape. 
Long allele-frequency and covariance trajectories were subsequently used to reconstruct $a_i$, $d_i$, and $f_{ij}$.  Forward simulations were performed with SLiM 4.0.1 in nucleotide mode, while the inverse-QLE analysis 
described in steps above was implemented in Python.

\subsection{Simulation setup and  fitness landscapes}
\label{sec:simulation_setup}
The simulations used a diploid Wright-Fisher population with $L$ biallelic loci and $N$ individuals, corresponding to $2N$ gametic haplotypes. The biallelic loci encoding and  diploid fitness function were the same as those introduced in Sec.~\ref{sec:model_and_fitness}, and exactly the same underlying fitness landscape was used across all initial conditions and stochastic realizations. 

Pairwise epistatic interactions were assigned to all locus pairs according to 
$$ f_{ij}\sim\mathcal N(0,\sigma_f^2), \qquad i<j. $$
The reference multilocus setting used $L=50$, corresponding to 1225 pairwise interactions, with $\sigma_f=0.002$.

Symmetric mutation was applied at a common per-locus rate $\mu$ while recombination was specified by a constant adjacent-locus probability $R_{\rm adj}$. 
For a pair of loci $i$ and $j$, the 
recombination fraction per generation
$r_{ij}$ 
is related to the adjacent-locus probability as
\begin{equation}
r_{ij} = \frac{1-\left(1-2R_{\rm adj}\right)^{|i-j|}}{2} .
\label{eq:sim_rij}
\end{equation}
Unless otherwise stated, the simulations used
$$ N=10^4,
\qquad
\mu=5\times10^{-4},
\qquad
R_{\rm adj}=0.05.$$

To sample different regions of allele-frequency space, five initial allele frequencies were considered,
$$p_0\in\{0.1,0.3,0.5,0.7,0.9\}, $$
corresponding to 
$$\chi_0 = 2p_0-1 \in \{-0.8,-0.4,0,0.4,0.8\}.$$
Ten independent stochastic realizations were generated for each $p_0$.

\subsection{Trajectory sampling and inverse reconstruction}

For each initial condition and independent realization, allele-frequency and covariance trajectories were recorded over $T=1000$ generations. Gametic statistics were sampled  every five generations from $t=20$ to $t=1000$, yielding 197 sampled states per realization. 
For each initial condition and sampling time, the corresponding gametic moments were averaged across realizations before further analysis. 
These time-resolved statistics were used as the input data to reconstruct $J_{ij}$, $f_{ij}$, $a_i$, and $d_i$ following the procedures described in Sec.~\ref{sec:Inference_diploid_fitness}.

For the single-locus inference, $\dot{\chi}_i(t)$ was estimated locally from temporally neighboring sampled states. Numerical regularization and state-dependent weighting were applied where required to stabilize covariance inversion and reduce the influence of states close to fixation.

\subsection{Numerical implementation details}
\label{sec:numerical_details}
For each initial condition and sampled generation, gametic moments were averaged across independent realizations before 
the inversion of the covariance matrix as in
the inference step in \eqref{eq:nmf_coupling}. This hence gave the direct couplings $J_{ij}$ from the averaged covariance matrix using the nMF relation in Sec.~\ref{sec:nMF_Jij}. 
For numerical stability, the covariance matrix was regularized as
$$\mathbf C_{\lambda} = \mathbf{C} + \lambda \overline{\mathbf{C}}_{\rm diag} , \qquad \lambda=10^{-6},$$
and its condition number was monitored.\\

Epistatic estimates from different initial conditions and sampled states were combined using state-dependent weights. For the stationary estimator we use
\begin{equation}
w_{ij}^{\rm stat}(p_0,t)
=
n_{\rm rep}(p_0,t)
\left[1-\chi_i^2(p_0,t)\right]
\left[1-\chi_j^2(p_0,t)\right],
\label{eq:sim_f_weight}
\end{equation}
which assigns larger weights to states that are far from fixation \textit{i.e.} $\chi_j$ far from $\{-1,+1\}$. Dynamic estimates were combined using 
the same formula and
inverse-variance weights based on the two endpoint states of each time interval.

Additive fitness and dominance
$a_i$ and $d_i$ were estimated locally from $\dot{\chi}_i(t)$ by fitting a quadratic polynomial to temporally neighboring sampled points. 
The weighted regression introduced in Sec.~\ref{sec:additive_dominance_inference} employed
\begin{equation}
w_i^{(a,d)}(p_0,t) = n_{\rm rep}(p_0,t)
\left[1-\chi_i^2(p_0,t)\right]^2.
\label{eq:sim_ad_weight}
\end{equation}
to reduces the influence of near-fixation states, as in that limit derivative noise is amplified. In all reconstructions of $a_i$ and $d_i$, the epistatic correction 
in \eqref{eq:ad_regression} was estimated using the
inferred $\hat f_{ij}$.

\subsection{Performance measures.}
\label{sec:measurements}
The basic principle of the testing done here is to compare the reconstructed parameters to the known values used in a simulation in a scatter-plot. When the points fall close to the diagonal in such a plot this is visual evidence that inference has been accurate, which can then be further quantified by normalized mean square root (as described below), or by other means. If on the other hand points do not fall close to the diagonal in a scatter-plot this indicates that one of the steps in the analysis is faulty, and usually that the underlying state is not in a QLE phase. We note that while points falling on the diagonal in reconstruction is not proof that the underlying state is in QLE it is a strong indication that it actually is so.

For a parameter $\theta$, our primary error measure is the relative mean square error (RMSE), denoted by $\varepsilon$ 
\begin{equation}
\varepsilon(\theta)
= \sqrt{\frac{1}{M} \sum_{m=1}^{M}
(\hat\theta_m-\theta_m)^2 }.
\end{equation}
Following a convention common in statistics
$\theta$ here stands for the true underlying value
(known in a simulation) 
while $\hat{\theta}$ for the inferred value. 
In Section~\ref{sec:numerical-validation} below we
report separately~$\varepsilon(\theta)$ of $a_i$, $d_i$, and $f_{ij}$ for stationary-weighted reconstruction.

To compare reconstruction accuracy across fitness components and evolutionary regimes, we further also define the normalized root-mean-square error (NRMSE) as
\begin{equation}
\operatorname{NRMSE}(\theta)
=
\frac{\operatorname{RMSE}(\theta)}{\sigma_\theta},
\qquad
\sigma_\theta
=
\sqrt{\frac{1}{M}\sum_{m=1}^{M}
(\theta_m-\bar\theta)^2},
\label{eq:nrmse}
\end{equation}
where $\sigma_\theta$ is the standard deviation of the true coefficients. An NRMSE below unity indicates better reconstruction than a constant predictor equal to the mean true coefficient. This normalization enables comparison across additive, dominance, and epistatic effects with different magnitudes.

To quantify the information available for dominance inference, we further define the dominance 
variation measure as
\begin{equation}
\mathcal I_{d,i} = \sum_k w_{ik}
\left[\chi_i(t_k)-\overline{\chi}_{i,w}\right]^2,
\label{eq:dominance_information}
\end{equation}
where $k$ indexes the sampled states and $\overline{\chi}_{i,w}$ is the weighted mean defined in Sec.~\ref{sec:additive_dominance_inference}. This quantity measures the weighted variation in allele frequency available for estimating the regression slope $-d_i$. Under an idealized independent-error model, the uncertainty in $\hat d_i$ scales approximately as $\mathcal I_{d,i}^{-1/2}$. 

\section{Numerical validation of dominance inference}
\label{sec:numerical-validation}
The overall structure of the tests to be reported is that we check for if we can accurately infer dominance the essentially new effect in diploid QLE. As discussed in 
Section~\ref{sec:additive_dominance_inference} we infer dominance together with additive fitness by linear regression, hence this is also a test on the accuracy of inference of additive fitness. Furthermore, this depends on the prior step of inferring epistasis, as described in Section~\ref{sec:epistasis_inference}, hence indirectly this is a test on epistatic fitness inference also.

In the diploid QLE framework, dominance enters through the term $-d_i\chi_i$, allowing $d_i$ to be identified from time-resolved allele-frequency trajectories once the additive and epistatic contributions are separated. We 
hence
use numerical simulations to quantify  the accuracy of dominance inference, assess the role of the reconstructed epistatic background, and determine the ranges of trajectory length, population size, recombination, mutation, and epistatic strength over which $d_i$ can be reliably recovered.

\subsection{Frequency-dependent signature of dominance}
\begin{figure} [h]
    \centering
    \includegraphics[width=0.5\linewidth]{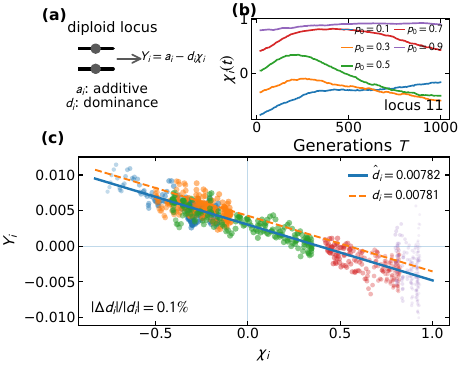}
    \caption{Frequency-dependent identification of dominance in diploid population. (a) Schematic of additive and dominance effects, with $Y_i\simeq a_i-d_i\chi_i$. 
    (b) Allele-frequency trajectories of a representative locus under five initial conditions, $p_0={0.1,0.3,0.5,0.7,0.9}$. (c) Epistasis-corrected $Y_i$ versus $\chi_i$, with colors consistent with those in (b). 
    The solid and dashed lines denote the weighted linear fit and the true relation, respectively. The inferred dominance coefficient closely matches the dominance fitness component in the 
    underlying evolutionary model. All parameters 
    are as in the reference setting in Table~\ref{tab:reference_parameters}.}
    \label{fig:dominance_signature}
\end{figure}

Given an
allele-frequency trajectory we infer dominance in a diploid population as follows. As stated  in \eqref{eq:ad_regression} and
shown schematically in Fig.~\ref{fig:dominance_signature}(a), the single-locus QLE relation reduces to $Y_i(t)\simeq a_i-d_i\chi_i(t)$ when the epistatic contributions have been accounted for.
The additive $a_i$ determines the intercept, and the dominance coefficient $d_i$ is encoded 
as the slope times minus one. Thus, variation in $\chi_i$ provides the information needed to
determine
dominance and additive selection, and to distinguish the two.

Figure~\ref{fig:dominance_signature}(b) shows the allele-frequency trajectories of a representative locus (locus 11) under five initial conditions. These trajectories explore different regions of allele-frequency space, providing a wide range of $\chi_i$. After 
subtracting the contribution from
the inferred epistatic field the resulting values of $Y_i$ exhibit an approximately linear dependence on $\chi_i$, as shown in Fig.~\ref{fig:dominance_signature}(c). The estimated dominance coefficients $\hat{d}_i$ by weighted regression 
indicated in the figure insert
agree closely with the true values $d_i$, with a relative error about $0.1\%$.

\subsection{Epistatic correction enables dominance inference}
\label{sec:dominance_scatters}
\begin{figure}[h]
    \centering    \includegraphics[width=0.5\linewidth]{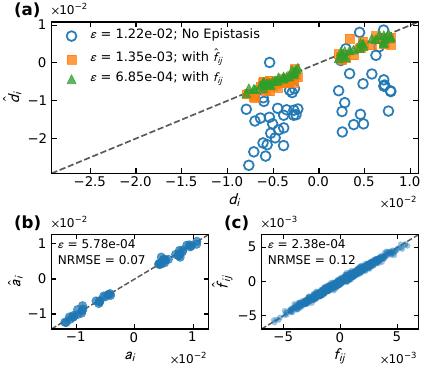}
    \caption{Scatter plots for diploid fitness. (a) dominance effects $d_i$ inferred without epistatic correction (blue circles), with reconstructed $\hat f_{ij}$ (yellow square), and with true $f_{ij}$ (green triangle); (b) additive $a_i$; and (c) pairwise epistasis $f_{ij}$. 
    All parameters follow the reference setting   in Table~\ref{tab:reference_parameters}, except for the mutation rate $\mu=5\times10^{-3}$.}
    \label{fig:di_scatter}
\end{figure}

We now repeat the procedure in Fig.~\ref{fig:dominance_signature} for all loci on the genome in a population to determine all additive fitness coefficients $a_i$, epistatic fitness coefficients $f_{ij}$ and dominance fitness coefficients $d_i$.
The $a_i$ and $f_{ij}$ are accurately recovered, as shown in Figs.~\ref{fig:di_scatter}(b) and (c).
Using the epistatic coefficients as input we find in 
Fig.~\ref{fig:di_scatter}(a) [green and yellow symbols] that dominance is also well inferred.
As is further shown in Fig.~\ref{fig:di_scatter}(a) [blue symbols], neglecting the epistatic correction leads to substantial deviations in the estimated $\hat{d}_i$. 
The RMSE reconstruction error using the inferred epistatic coefficients (yellow symbols) is here $1.35\times10^{-3}$,
only two times larger than using the true underlying parameter ($6.85\times10^{-4}$, green symbols). This discrepancy provides a benchmark for assessing the errors propagated from epistatic inference into inference of dominance, here clearly a minor effect.

\subsection{Dominance inference error versus population size and trajectory length}
\label{sec:accuracy_N_T}
\begin{figure}[htbp]
    \centering
\includegraphics[width=0.5\linewidth]{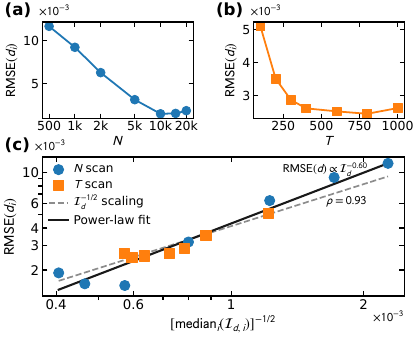}
    \caption{ Dependence of dominance reconstruction accuracy on population size and trajectory length. RMSE of inferred dominance coefficients $d_i$ versus (a) population size $N$ and (b) trajectory length $T$. (c) RMSE versus the inverse square root of the median dominance information, $[\mathrm{median}i(\mathcal I{d,i})]^{-1/2}$, combining both scans. The dashed line indicates the expected inverse-square-root scaling, and the solid line is a power-law fit with exponent $-0.6$. The correlation coefficient is $\rho=0.93$. All other parameters were fixed at their reference values.}
    \label{fig:TN_scan}
\end{figure}

Here the effects of population size $N$ and trajectory length $L$ on the reconstruction error of dominance are studied. 
As shown in Fig.~\ref{fig:TN_scan}(a), increasing $N$ substantially reduces $\mathrm{RMSE}(d_i)$, showing that finite-population fluctuations are a major source of reconstruction error. 
Increasing $T$ substantially also improves the reconstruction of $d_i$, particularly for short trajectories, but the improvement gradually saturates as additional temporal observations provide diminishing information, which is shown in Fig.~\ref{fig:TN_scan}(b).

To further examine whether the reconstruction error follows the information-dependent scaling 
introduced
in Sec.~\ref{sec:measurements}, we plot $\mathrm{RMSE}(d)$ against $[\mathrm{median}_i(\mathcal I_{d,i})]^{-1/2}$  in Fig.~\ref{fig:TN_scan}(c).
The results from the $N$ and $T$ scans follow a common trend, indicating that the accuracy of dominance inference is 
mainly determined by the information available in the linear regression step.

\subsection{Parameter regime for reliable dominance inference}
\begin{figure}[h!]
    \centering    \includegraphics[width=0.5\linewidth]{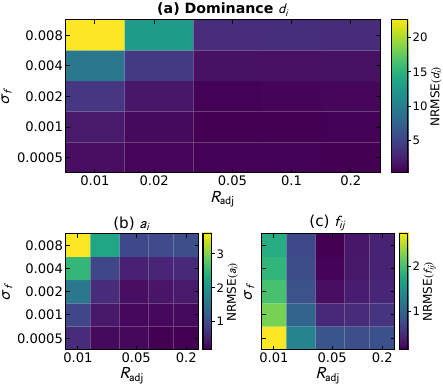}
    \caption{Reconstruction errors across epistatic strength $\sigma(f)$ and recombination probability $R_{\rm adj}$: (a) RMSE of dominance coefficients $d_i$, (b) RMSE of additive coefficients $a_i$, and (c) normalized RMSE of pairwise epistatic coefficients $f_{ij}$. Other parameters were fixed at their reference values}
    \label{fig:sigmaf_Radj_diagram}
\end{figure}

Here we present how epistatic strength $\sigma_f$and recombination probability $R_{\rm adj}$ jointly affect the reliability of dominance inference.  
As shown in Fig.~\ref{fig:sigmaf_Radj_diagram}(a), the normalized reconstruction error of $d_i$ increases rapidly with $\sigma_f$, particularly with weak recombination. At $R_{\rm adj}=0.01$, strong epistasis leads to an NRMSE exceeding 20, indicating a substantial loss of reconstruction accuracy. Increasing $R_{\rm adj}$ reduces the error, while weak epistasis allows accurate dominance reconstruction over a broader range of tested recombination probabilities. Such trends are consistent with the QLE requirement that recombination suppresses the linkage disequilibrium generated by selection and can be attributed either
to the naive mean-field inference formula
\eqref{eq:nmf_coupling}
is not accurate enough in these parameter ranges, 
or that
these populations are not in quasi-linkage equilibrium, \textit{i.e.} the gamete probability distributions are not well modeled as in
\eqref{eq:qle_distribution}. In any case, the inference pipeline studied here does not yield accurate dominance inference at comparatively large epistatic fitness.

Reconstruction when varying additive fitness 
$a_i$ exhibits a similar but less pronounced dependence, as shown in Fig.~\ref{fig:sigmaf_Radj_diagram}(b).
In contrast, Fig.~\ref{fig:sigmaf_Radj_diagram}(c) shows that the normalized error of epistatic reconstruction is relatively high under weak recombination, particularly at small $\sigma_f$, where the underlying epistatic signal is weak. 
In summary, the
results provide a broad region of weak epistasis and sufficiently strong recombination in which dominance can be reliably inferred, the reconstruction accuracy degrades once epistatic selection becomes strong relative to recombination.

\subsection{Mutation dependence of dominance inference}
\begin{figure}[h!]
    \centering
    \includegraphics[width=0.5\linewidth]{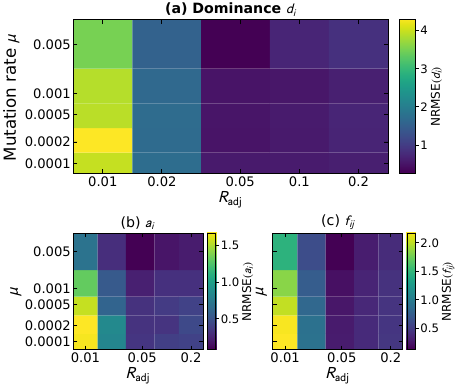}
    \caption{Dependence of diploid fitness reconstruction on mutation and recombination. NRMSEs of (a) dominance $d_i$, (b) additive $a_i$, and (c) pairwise epistatic $f_{ij}$ coefficients across mutation rate $\mu$ and adjacent-locus recombination probability $R_{\rm adj}$). All other parameters were fixed at their reference values.}
    \label{fig:mutation_scan}
\end{figure}

We 
finally 
in Figure~\ref{fig:mutation_scan} consider
the effect of symmetric mutation on dominance reconstruction

across different recombination rates quantified by the 
adjacent-locus probability $R_{\rm adj}$.
As shown in Fig.~\ref{fig:mutation_scan}(a), dominance reconstruction is primarily controlled by recombination, with errors decreasing gradually as $R_{\rm adj}$ increases. At weak recombination, increasing $\mu$ moderately reduces the reconstruction error, consistent with the additional relaxation of gametic associations induced by mutation. At stronger recombination, the error remains relatively low and shows only weak dependence on $\mu$. Similar trends are observed for additive and epistatic reconstruction in Figs.~\ref{fig:mutation_scan}(b) and (c), respectively.

The results here show that dominance inference is relatively robust to variations in mutation rate when recombination is sufficiently strong, whereas increasing mutation alone cannot fully compensate for weak recombination.

\subsection{Executive summary of the numerical tests}
The parameter scans delineate the reliable regime for dominance inference in diploid populations and demonstrate the critical roles of recombination and finite-population fluctuations in determining reconstruction accuracy.
Correcting for the inferred epistatic background substantially improves dominance reconstruction. Increasing population size and the amount of informative temporal observations generally improves inference, highlighting the importance of controlling stochastic fluctuations and resolving allele-frequency dependence. Accurate dominance reconstruction is favored by weak epistasis and sufficiently strong recombination, whereas strong epistasis combined with weak recombination produces substantial errors. Mutation can partially reduce reconstruction errors under weak recombination, although its influence is generally less pronounced than that of recombination over the parameter ranges examined.

\section{Discussion and Conclusion}

\label{sec:discussion}

We have developed a quasi-linkage equilibrium (QLE) framework for inferring dominance, additive, 
and pairwise 
epistatic fitness effects in diploid populations. A central feature of the diploid formulation is that dominance arises from interactions between homologous alleles which
cannot be represented by
a coupling in the gamete-pool distribution. Instead, it introduces a characteristic frequency-dependent term, $-d_i\chi_i$, to the single-locus dynamics. 
This distinct dependence of allele-frequency changes on $\chi_i$ allows dominance to be disentangled from additive selection. Our numerical results demonstrate that this mechanism enables accurate reconstruction of dominance coefficients from time-resolved population data.

Taking into account of multilocus epistasis is essential to the 
accuracy of the dominance reconstruction. Since epistatic interactions enter the allele-frequency dynamics, neglecting them severely biases the inferred dominance: inferring pairwise epistasis from gametic correlations and subtracting its contribution from the single-locus dynamics markedly improves accuracy. Comparisons using the true epistatic coefficients further identify error propagation from epistatic inference as a major source of residual error, underscoring the need to jointly infer additive, dominance, and epistatic effects in diploid fitness landscapes.

The numerical analyses further clarify the statistical and evolutionary conditions required for accurate dominance inference. 
On the sampling side, larger population sizes suppress finite population fluctuations and longer trajectories improve accuracy until temporal information saturates. Specifically, separating additive and dominance effects requires not only sufficient observations but also adequate allele-frequency variation.
On the dynamical side, 
within the QLE framework,
reconstruction remains accurate under weak epistasis or strong recombination, but deteriorates when strong epistasis combines with weak recombination, 
while symmetric mutation plays
a weaker, secondary role in relaxing gametic associations. 
Taken together these results map out the practical regime of reliability for diploid QLE inference without implying a sharp phase boundary.

The present framework 
is restricted to
random mating, symmetric mutations, and a fitness landscape truncated at pairwise 
epistasis. 
As discussed
in Sections~\ref{sec:model_and_fitness}
and~\ref{sec:evolutionary-operators-QLE-regime}
simplifying assumptions have also been made on the form of the fitness functions and the gamete genotype distributions, such that we have assumed the same probability distribution over female and male gametes. 
The derived analytical relations 
rely on weak selection and weak linkage disequilibrium, while their numerical implementation requires sufficiently accurate estimates of gametic correlations and allele-frequency changes. Strong linkage disequilibrium, higher-order fitness interactions, or limited temporal information may therefore reduce reconstruction accuracy. Extending the present framework to encompass more general dominance–epistasis interactions, nonrandom mating, heterogeneous population structures 
and more biological realism
are
promising directions for future work.

Nevertheless,
our work establish a QLE-based approach for reconstructing dominance as well as additive and epistatic fitness effects in diploid populations. By combining the statistical information contained in gametic correlations with the frequency-dependent signatures of single-locus dynamics, the method provides a route toward inferring diploid multilocus fitness landscapes from evolutionary time series.



\section*{Acknowledgements}
We thank John Barton for discussions.
The work of H.L.Z. was sponsored by the National Natural Science Foundation of China (Grant No. 11705097) and the China Scholarship Council (Grant No. 202508320441).  We thank the National Academic
Infrastructure for Supercomputing in Sweden (NAISS) for compute resources and data storage under project 2026/3-451. 

\appendix

\section{Reference simulation parameters}
Unless otherwise stated, all simulations used the reference parameters listed in Table~\ref{tab:reference_parameters}. Parameter scans varied only \textbf{a} specified quantity or quantities while keeping the remaining parameters fixed at their reference values. Each setting was evaluated for $p_0\in\{0.1,0.3,0.5,0.7,0.9\}$, with 10 independent realizations per initial condition.
\begin{table}[h!]
\centering
\caption{Reference parameters used in the simulations unless otherwise stated.}
\label{tab:reference_parameters}
\begin{tabular}{lcc}
\hline \hline
Parameter & Symbol & Reference value \\
\hline
Number of loci & $L$ & $50$ \\
Population size & $N$ & $10^4$ \\
Trajectory length & $T$ & $10^3$ \\
Mutation rate & $\mu$ & $5\times10^{-4}$ \\
Recombination probability & $R_{\rm adj}$ & $0.05$ \\
Epistatic-effect scale & $\sigma_f$ & $2\times10^{-3}$ \\
\hline\hline
\end{tabular}
\end{table}
\section{Diploid selection in the spin representation}
\label{app:diploid_selection}
Reproductive fitness is defined as
\begin{equation}
W(\bm{x},\bm{y}) = \exp[F(\bm{x},\bm{y})].
\label{eq:WexpF}
\end{equation}
where $F(\bm{x},\bm{y})$ quantifies the
propensity of an offspring of individuals 
with genomes $\bm{x}$ and $\bm{y}$ 
to generate further offspring
and $W(\bm{x},\bm{y})$ is a positive weight distribution.
The post-selection
distribution 
over diploid genomes
is then
\begin{equation}
P_t^{S}(\bm{x},\bm{y})
= \frac{P_t(\bm{x})P_t(\bm{y})
e^{F(\bm{x},\bm{y})}}{\overline W_t},
\label{eq:post_selection_diploid}
\end{equation}
\textbf{where}
\begin{equation}
\overline W_t
= \sum_{\bm{x},\bm{y}} P_t(\bm{x})P_t(\bm{y})
e^{F(\bm{x},\bm{y})}.
\end{equation}
is the average instantaneous weight.
The distribution 
$P_t^{S}$ defined by \eqref{eq:post_selection_diploid} is a normalized probability distribution over the pair of haploid genomes $\bm{x}$ and $\bm{y}$.

Using $A_i=(x_i+y_i)/2$ and $D_i=(1-x_iy_i)/2$ as defined in Eq.~\eqref{eq:diploid_variables}, 
the fitness can be rewritten as
\begin{equation}
\begin{aligned}
F(\bm{x},\bm{y})
= &\frac12\sum_i a_i(x_i+y_i)
- \frac12\sum_i d_i x_i y_i\\
& + \frac14\sum_{i<j}f_{ij}(x_i+y_i)(x_j+y_j)
+\mathrm{const}.
\end{aligned}
\label{eq:fitness_spin}
\end{equation}

Consequently, after selection the diploid distribution has the
$2L$-spin exponential form
\begin{equation}
    \begin{aligned}
P_t^S(\bm{x},\bm{y})
\propto \exp\Bigg[
&\sum_i\left(h_i+\frac{a_i}{2}\right)(x_i+y_i)\\
& + \sum_{i<j} \left(J_{ij}+\frac{f_{ij}}{4}\right)
(x_i x_j+y_i y_j) \\
&- \frac12\sum_i d_i x_i y_i
+ \frac14\sum_{i<j}f_{ij}
(x_i y_j+y_i x_j) \Bigg].
\label{eq:selected_2L_gibbs}
\end{aligned}
\end{equation}

Equation~\eqref{eq:selected_2L_gibbs} shows explicitly the different effects of epistasis and dominance. In particular, the coefficient of each same-gamete pairwise term, $x_i x_j$ or $y_i y_j$, is shifted as
$$J_{ij} \to J_{ij}+\frac{f_{ij}}{4}.$$
Thus, pairwise epistatic selection generates a leading-order increment $f_{ij}/4$ in the within-gamete coupling. At the same time, epistasis also generates the cross-gamete terms $x_i y_j+y_i x_j$. In contrast, dominance produces the same-locus cross-homolog coupling $-d_i x_i y_i/2$, rather than a persistent within-gamete pairwise coupling analogous to $J_{ij}$.

\section{Effect of symmetric mutation}
\label{app:mutation}

Here we isolate the effect of symmetric mutation on the gamete-pool distribution and its low-order moments. Let $Q_t(\bm z)$ denote the distribution of gametes immediately before mutation, after all preceding life-cycle processes, including selection, meiosis, and recombination. Mutation then maps $Q_t$ to the gamete distribution of the next generation according to
\begin{equation}
P_{t+1}(\bm u)
=
\sum_{\bm z}
M(\bm u\mid\bm z)\,
Q_t(\bm z),
\label{eq:mutation_update}
\end{equation}
where the symmetric mutation kernel $M(\bm u\mid\bm z)$ is defined in Eq.~\eqref{eq:mutation_kernel} of the main text.

For a single locus $i$, conditional on the pre-mutation state $z_i$,
\begin{equation}
\langle u_i\mid z_i\rangle
=
(1-\mu_i)z_i+\mu_i(-z_i)
=
(1-2\mu_i)z_i.
\label{eq:mutation_conditional_mean}
\end{equation}
Hence the single-locus mean transforms as
\begin{equation}
\chi_i^{\mathrm{post}}
= (1-2\mu_i)\chi_i^{\mathrm{pre}}.
\label{eq:mutation_chi}
\end{equation}

Because mutation acts independently at different loci,
\begin{equation}
\langle u_i u_j\mid z_i,z_j\rangle
= (1-2\mu_i)(1-2\mu_j)z_i z_j,
\qquad i\neq j.
\label{eq:mutation_pair_conditional}
\end{equation}
The connected pairwise correlation therefore transforms as
\begin{equation}
C_{ij}^{\mathrm{post}}
= (1-2\mu_i)(1-2\mu_j)
C_{ij}^{\mathrm{pre}}.
\label{eq:mutation_covariance}
\end{equation}

For a common mutation rate, $\mu_i=\mu$, pairwise gametic correlations are therefore attenuated by a factor $(1-2\mu)^2$ per generation.

\section{Exact one-generation recursion}
\label{app:one-recursion}
Here we specify the exact deterministic one-generation update underlying the QLE approximation.

Let $\mathcal R(\bm z\mid\bm x,\bm y)$ denote the probability that meiosis and recombination in a diploid individual with parental haplotypes $\bm x$ and $\bm y$ produces the gamete $\bm z$. After random mating and diploid selection, the parental  pair $(\bm x,\bm y)$ is sampled with probability
\begin{equation}
P_t^{\mathrm{sel}}(\bm x,\bm y)
=\frac{P_t(\bm x)P_t(\bm y)
e^{F(\bm x,\bm y)}}{\overline W_t},
\label{eq:selected_diploid_distribution}
\end{equation}
where
\begin{equation}
\overline W_t
=\sum_{\bm x,\bm y}
P_t(\bm x)P_t(\bm y)
e^{F(\bm x,\bm y)}
\label{eq:mean_fitness}
\end{equation}
is the mean reproductive fitness.

The gamete distribution immediately after meiosis and recombination, but before mutation, is therefore
\begin{equation}
Q_t(\bm z) =\sum_{\bm x,\bm y}
\mathcal R(\bm z\mid\bm x,\bm y)
\frac{P_t(\bm x)P_t(\bm y)
e^{F(\bm x,\bm y)}}{
\overline W_t}.
\label{eq:premutation_gamete_distribution}
\end{equation}
Applying the mutation kernel then gives the gamete-pool distribution in the next generation,
\begin{equation}
P_{t+1}(\bm u)
=
\sum_{\bm z}
M(\bm u\mid\bm z)\,
Q_t(\bm z).
\label{eq:exact_generation_map_compact}
\end{equation}
Equivalently, combining the two steps,
\begin{equation}
P_{t+1}(\bm u)
=
\sum_{\bm x,\bm y,\bm z}
M(\bm u\mid\bm z)
\mathcal R(\bm z\mid\bm x,\bm y)
\frac{
P_t(\bm x)P_t(\bm y)
e^{F(\bm x,\bm y)}
}{
\overline W_t
}.
\label{eq:exact_generation_map}
\end{equation}
Equation~\eqref{eq:exact_generation_map} is the exact deterministic one-generation map under the model assumptions. The QLE equations in the main text are obtained by expanding this recursion under weak selection and weak linkage disequilibrium.

\section{Derivation of the pairwise QLE coupling dynamics}
\label{app:Jij_dynamics}
Here we derive the discrete-time QLE dynamics of the pairwise gametic coupling \(J_{ij}\) used in the main text. We retain terms to leading order in weak selection and weak linkage disequilibrium and neglect terms of \(O(\epsilon^2)\). For simplicity, a common symmetric mutation rate \(\mu_i=\mu\) is assumed.

\subsection{Leading-order update of the pairwise coupling}

Using the leading-order relation $C_{ij}=v_i v_jJ_{ij}+O(J^2)$ in Eq.~\eqref{eq:weak_coupling_relation}, we derive the one-generation evolution of $J_{ij}$. As shown in Appendix~\ref{app:diploid_selection},  diploid selection onto the same-gamete pairwise coupling by $\frac{f_{ij}}{4}$.
Recombination subsequently retains a fraction of $(1-r_{ij})$ of the pre-existing gametic association. Thus, before mutation
$$J_{ij}^{\rm pre\mbox{-}mut}(t+1)
= (1-r_{ij})J_{ij}(t)
+ \frac{f_{ij}}{4}.
\label{eq:app_J_premutation}
$$

Symmetric mutation further attenuates pairwise gametic correlations by $(1-2\mu)^2$ [see Appendix~\ref{app:mutation}]. Since $C_{ij}=v_i v_jJ_{ij}+O(J^2)$, the same factor applies to $J_{ij}$ to leading QLE order. The resulting one-generation recursion is
\begin{equation}
J_{ij}(t+1)
= (1-2\mu)^2\left[(1-r_{ij})J_{ij}(t)
+\frac{f_{ij}}{4}\right].
\label{eq:app_J_recursion}
\end{equation}

\subsection{Stationary QLE relation}

At stationary QLE,
$J_{ij}(t+1)
= J_{ij}(t) = J_{ij}^{\mathrm{QLE}}.$
Substitution into Eq.~\eqref{eq:app_J_recursion} and solving for $f_{ij}$, 
\begin{equation}
f_{ij}
= 4J_{ij}^{\mathrm{QLE}}
\left[ \frac{1}{(1-2\mu)^2}
- (1-r_{ij}) \right].
\label{eq:app_f_stationary_exact}
\end{equation}
For weak symmetric mutation, $\frac{1}{(1-2\mu)^2} \simeq 1+4\mu$
and then
\begin{equation}
f_{ij} \simeq 4(r_{ij}+4\mu)J_{ij}^{\mathrm{QLE}}.
\label{eq:app_f_stationary_weakmu}
\end{equation}
Equation~\eqref{eq:app_f_stationary_weakmu} is the weak-mutation form of the exact discrete-generation stationary relation, which is also the stationary relation obtained from the corresponding continuous-time QLE dynamics. For inference, the theoretical coupling $J_{ij}^{\mathrm{QLE}}$ is replaced by its reconstructed value $\hat J_{ij}$ in Eq.~\eqref{eq:nmf_coupling}.

\subsection{Dynamic relation for time-resolved data}

Time-resolved data allow $f_{ij}$ to be inferred without assuming stationary QLE. Defining $m\equiv(1-2\mu)^2$ and $q_{ij}\equiv m(1-r_{ij})$, iteration of the one-generation recursion, Eq.~\eqref{eq:app_J_recursion}, over \(\Delta\) generations gives
\begin{equation}
J_{ij}(t+\Delta)
=
q_{ij}^{\Delta}J_{ij}(t)
+
\frac{m f_{ij}}{4}
\frac{1-q_{ij}^{\Delta}}
{1-q_{ij}} .
\label{eq:app_J_multistep}
\end{equation}
Solving for $f_{ij}$ and replacing the theoretical couplings by their reconstructed values yields the dynamic estimator
\begin{equation}
\hat f_{ij}^{\rm dyn} = \frac{4(1-q_{ij})}
{m(1-q_{ij}^{\Delta})} \left[\hat J_{ij}(t+\Delta) -q_{ij}^{\Delta}\hat J_{ij}(t) \right].
\label{eq:app_f_dynamic_estimator}
\end{equation}
Unlike the stationary estimator, Eq.~\eqref{eq:app_f_dynamic_estimator} explicitly retains the transient evolution of the pairwise coupling and therefore exploits information from trajectories that have not fully relaxed to stationary QLE.

\section{Single-locus dynamics}
\label{app:single_locus_dynamics}

Under weak selection, the first-order change in the gametic mean at locus \(i\) is
\begin{equation}
\Delta\chi_i^{\rm sel}
=
\operatorname{Cov}(A_i,F)
+
O(\epsilon^2).
\label{eq:app_chi_selection_cov}
\end{equation}
At linkage equilibrium to leading order, with \(v_i=1-\chi_i^2\), the required moments are
\begin{equation}
\begin{aligned}
\operatorname{Var}(A_i)&=\frac{v_i}{2},
\\
\operatorname{Cov}(A_i,D_i) &=-\frac{\chi_i v_i}{2},
\\
\operatorname{Cov}(A_i,A_iA_j)
&=\frac{v_i}{2}\chi_j
\quad (j\neq i).
\end{aligned}
\label{eq:app_single_locus_moments}
\end{equation}
Substituting the diploid fitness function then gives
\[
\Delta\chi_i^{\rm sel}
=
\frac{v_i}{2}
\left[
a_i-d_i\chi_i+\sum_{j\neq i}f_{ij}\chi_j
\right]
+
O(\epsilon C,\epsilon^2).
\]

Symmetric mutation contributes
\(\Delta\chi_i^{\rm mut}=-2\mu_i\chi_i\) to leading order. Combining selection and mutation, and taking the weak-effect continuous-time limit
\(\chi_i(t+1)-\chi_i(t)\simeq\dot{\chi}_i\), yields
\begin{equation}
\dot{\chi}_i
=
\frac{1-\chi_i^2}{2}
\left[
a_i-d_i\chi_i
+\sum_{j\neq i}f_{ij}\chi_j
\right]
-2\mu_i\chi_i
\label{eq:app_single_locus_dynamics}
\end{equation}
Rearranging this single-locus QLE relation gives the inference equation of the additive and dominance coefficients in Sec.~\ref{sec:additive_dominance_inference}.

\bibliographystyle{unsrt}
\bibliography{refs}

\end{document}